\documentclass[twocolumn,prl,superscriptaddress,amsmath,amssymb]{revtex4-2}
\usepackage{graphicx,color,dsfont}
\usepackage{mathtools,amsbsy}
\usepackage[T1]{fontenc}
\usepackage[colorlinks=true, urlcolor=blue, citecolor=blue, linkcolor=blue]{hyperref}

\def\no{\noindent}
\def\nn{\nonumber}
\newcommand{\up}{\uparrow}
\newcommand{\dn}{\downarrow}
\begin{document}


\title{Singular quantum geometry at a superconducting Lifshitz transition}
\author{A. Sinner}
\email{andreas.sinner@uni.opole.pl}
\author{V.A. Stephanovich}
\affiliation{Institute of Physics, University of Opole, Oleska 48, 45-052 Opole, Poland}
\author{M. Lewenstein}
\affiliation{ICFO – Institut de Ciencies Fotoniques, The Barcelona Institute of Science and Technology, 08860 Castelldefels (Barcelona), Spain}

\begin{abstract}
On a checkerboard lattice, a Haldane-type gap produces a nearly flat lower Chern band. On-site singlet pairing appears as chiral $d+id$ within this band, but at the band edge it couples only to the upper band. An exact two-band solution at the $M$ point reveals a topological transition set by a superconducting Lifshitz mass, shifted from the normal-state Lifshitz point. There, the quantum geometry of the lowest pair-breaking transition develops a singular contour and the spin Hall response jumps between quantized plateaus---both physical signatures of this transition in the paired state.
\end{abstract}

\maketitle

\no
{\it Introduction.} Quadratic chiral bands are a sensitive setting in which band topology, interactions, and superconductivity become intertwined. Unlike a Dirac point, a quadratic chiral band has a finite density of states and is therefore unstable against weak perturbations such as spin--orbit coupling, strain, and electronic interactions~\cite{Sun2009QBCP}. Checkerboard-type electronic structures have recently been realized experimentally~\cite{Hu2023}. A gap of Haldane type turns the lower band of the checkerboard model into a nearly flat Chern band~\cite{Sun2011,Neupert2011,Sheng2011} with a zero-energy ring around the band edge (i.e. global spectral minimum), which contracts to a point and disappears upon tuning the filling. 
This process is generally referred to as the Lifshitz transition~\cite{Lifshitz1960,Blanter1994,Volovik2017}. Its thermodynamic signatures, and the fate of superconductivity in related flat-band systems, were studied in Refs.~\cite{Sinner2026b,Sinner2026}. In those particle-hole-symmetric four-band constructions the two conjugate sectors carry opposite topological charges, so that the transition is topologically trivial as a whole.

\begin{figure}[t]
\includegraphics[width=\columnwidth]{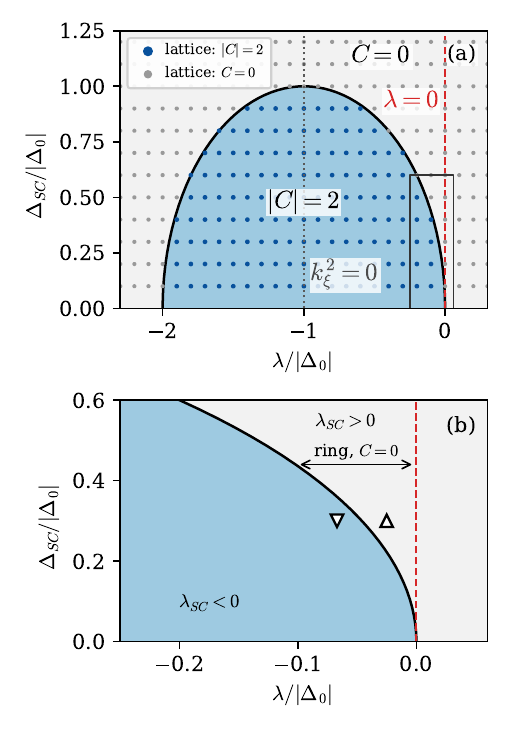}
\caption{
	(a) Phase diagram of Eq.~(\ref{eq:BdG}). Shading: $\lambda^{}_{SC}<0$, i.e., $k_\xi^4+\Delta_{SC}^2<\Delta_0^2$; dots: lattice Chern number of the occupied BdG bands~\cite{Fukui2005}. Dashed red: normal-state Lifshitz point $\lambda=0$; dotted vertical line at $\lambda/|\Delta^{}_0|=-1$ in (a): flat band at the Fermi level, $k^2_\xi=0$. (b) Zoom into the rectangle in (a): for $\lambda^{}_{SC}>0>\lambda$ the normal state has a Fermi ring but the system is in the singular-metric phase. Triangles: parameters of Figs.~\ref{fig:Visual} and \ref{fig:Cond}, $\lambda^{}_{SC}=-0.02$ (down-pointing, Chern phase) and $\lambda^{}_{SC}=+0.02$ (up-pointing, singular-metric phase), both at $\Delta^{}_{SC}=0.3$.
}
\label{fig:Phase}
\end{figure}

Here we ask what becomes of the Lifshitz transition when the active Chern band develops superconducting order. We consider the simplest pairing, an on-site singlet amplitude $\Delta^{}_{SC}$, and treat the Bogoliubov--de Gennes (BdG) problem without projecting onto the band. Projection alone would suggest a chiral $d+id$ superconductor whose topology changes exactly at the normal-state Lifshitz point. We show the following. (i)~At the band edge the pairing is purely interband, so that the topological transition is controlled by a superconducting Lifshitz mass $\lambda^{}_{SC}$ [Eq.~\eqref{eq:lamSC} below]: the Bogoliubov levels closest to zero energy at the band edge lie at $\pm\lambda^{}_{SC}$, and without pairing $\lambda^{}_{SC}$ reduces to the normal-state Lifshitz mass $\lambda$, Eq.~\eqref{eq:LifPar}. The phase with Chern number $|{\cal C}|=2$ occupies a half-disk of the phase diagram (Fig.~\ref{fig:Phase}). 
We refer to the phase within this half-disk as the {\it Chern phase}. 
(ii)~The band-resolved quantum geometric tensor of the {\em{Bogoliubov pair}}---the two Bogoliubov states closest to zero energy, between which the lowest pair-breaking transition occurs---becomes rank deficient on a contour that nucleates at the $M$ point exactly at $\lambda^{}_{SC}=0$. 
We call this phase the {\it singular-quantum-metric phase}, or {\it singular-metric phase} for short. 
(iii)~The static spin Hall conductivity switches between quantized plateaus, while a sub-gap resonance marks the Chern  phase.

\no
{\it Model.}---The checkerboard quadratic chiral band (QCB) model of Sun {\it et al.}~\cite{Sun2009QBCP} with a Haldane-type gap~\cite{Haldane1988,Sun2011,Neupert2011,Sheng2011} reads in the sublattice basis~\cite{PRB}
\begin{equation}
\label{yi1}
H^{}_{\rm QCB} = h^{}_0\sigma^{}_0 + h^{}_1\sigma^{}_1 + h^{}_2\sigma^{}_2 + h^{}_3\sigma^{}_3 ,
\end{equation}
with $h^{}_0 = t(\cos k^{}_1 + \cos k^{}_2) - \epsilon^{}_0$, $h^{}_1 = 4t\cos(k^{}_1/2)\cos(k^{}_2/2)$, $h^{}_2 = \Delta^{}_{0}\sin(k^{}_1/2)\sin(k^{}_2/2)$, and $h^{}_3 = t(\cos k^{}_1 - \cos k^{}_2)$. The gap $h^{}_2$ has the same sign for both spin projections and breaks time-reversal symmetry; the lower band carries Chern number $-1$ per spin, and for $\Delta^{}_0=0$ it is exactly flat, $E^{}_l=-(2t+\epsilon^{}_0)$~\cite{PRB}. Near the $M$ point, $(k^{}_1,k^{}_2)=(\pi,\pi)$, and in units of $t/2$,
\begin{equation}
\label{eq:asym}
H^{}_{\rm QCB} \simeq (k^2+k^2_\xi)\sigma^{}_0 + 2k^{}_1k^{}_2 \sigma^{}_1 + \Delta^{}_{0}\sigma^{}_2 + (k^2_1 - k^2_2) \sigma^{}_3 ,
\end{equation}
where $k$ is measured from $M$ and $k^2_\xi\equiv-(2t+\epsilon^{}_0)/(t/2)$ is the energy of the flat part of the band. The bands are $E^{}_{u,l} = k^2 + k^2_\xi \pm R(k)$ with $R(k)=(k^4 + \Delta^{2}_{0})^{1/2}$. For $k^2_\xi>0$ the lower band crosses zero on a ring, $k^2_0 = (\Delta_0^2-k_\xi^4)/(2k_\xi^2)$, which exists for $\lambda<0$ and shrinks to $M$ at the normal-state Lifshitz point $\lambda=0$, where
\begin{equation}
\label{eq:LifPar}
\lambda = k^2_\xi - |\Delta^{}_0| .
\end{equation}
For $k^2_\xi<0$ the band is completely filled and the normal state is a Chern insulator.  
 
We add on-site singlet pairing. In the sublattice Nambu basis $(a^{}_{{\bf k}\up},b^{}_{{\bf k}\up},a^\dagger_{-{\bf k}\dn},b^\dagger_{-{\bf k}\dn})$,
\begin{equation}
\label{eq:BdG}
H^{}_{\rm BdG}({\bf k}) = \left(
\begin{array}{cc}
H^{}_{\rm QCB}({\bf k}) & \Delta^{}_{SC}\mathds 1 \\
\Delta^{}_{SC}\mathds 1 & -H^\ast_{\rm QCB}(-{\bf k})
\end{array}
\right) .
\end{equation}
In the band basis the on-site pairing has intra- and interband elements $\Delta_{ab}(\mathbf k)=\Delta_{SC}\langle a,\mathbf k|\mathcal K|b,-\mathbf k\rangle$ ($\mathcal K$ is complex conjugation,
$a,b=l,u$). The intraband elements have modulus $\Delta_{SC}k^2/R(k)$ and phases winding twice around $M$, in opposite senses for the two bands. The gap element at the Fermi surface $\Delta_{ll}$
has chiral $d+id$ symmetry~\cite{PRB}. The interband elements have modulus $\Delta_{SC}|\Delta_0|/R(k)$. At $M$ point the band states are the chiral orbitals $(\mathrm{sgn}\Delta_0\,i,\pm1)/\sqrt2$ for $|l\rangle$ and $|u\rangle$, respectively, so that $\langle l|\mathcal K|l\rangle=0$ and $\langle l|\mathcal K|u\rangle=-1$, i.e. at the band edge, where the Lifshitz transition takes place, the on-site pairing is purely interband, $\Delta_{lu}=-\Delta_{SC}$.

\no
{\it Exact solution at the $M$ point and phase diagram.}---At $M$ point, Eq.~(\ref{eq:BdG}) decouples into the blocks $(|u\up\rangle,|\bar l\dn\rangle)$ and $(|l\up~\rangle,|\bar u\dn\rangle)$, where the bar denotes the hole state. The first is spanned by the particle state $|u\up\rangle$ and the hole state $|\bar l\dn\rangle$ (energies $\lambda+2|\Delta^{}_0|$ and $-\lambda$):
\begin{equation}
\label{eq:Mblock}
\left(\begin{array}{cc} \lambda+2|\Delta^{}_0|  & -\Delta^{}_{SC} \\ -\Delta^{}_{SC} & -\lambda \end{array}\right) = |\Delta^{}_0|\sigma^{}_0 + k^2_\xi\sigma^{}_3 -\Delta^{}_{SC}\sigma^{}_1 .
\end{equation}
The second, spanned by $|l\up\rangle$ and $|\bar u\dn\rangle$, is its particle-hole conjugate. The two levels closest to zero are therefore $\pm\lambda^{}_{SC}$ with
\begin{equation}
	\label{eq:lamSC}
	\lambda^{}_{SC} = \sqrt{k_\xi^4+\Delta^2_{SC}}-|\Delta^{}_0| ,
\end{equation}
the superconducting Lifshitz mass introduced above. This result is exact also on the lattice, since $h^{}_1=h^{}_3=0$ at the $M$ point. For the asymptotic model~\eqref{eq:asym} the full spectrum is $\pm E^{}_\pm$ with
\begin{equation}
	\label{eq:spec}
	E^2_\pm = \Delta^2_{SC} + \xi^2 + R^2 \pm 2\sqrt{\Delta_0^2\Delta_{SC}^2+\xi^2R^2} ,
\end{equation}
where $\xi=k^2+k^2_\xi$. The product of the two branches is the determinant of the Bogoliubov--de Gennes Hamiltonian,
\begin{equation}
	\label{eq:det}
	E^2_+E^2_- = \bigl(\xi^2+\Delta^2_{SC}-R^2\bigr)^2 + 4\Delta^2_{SC}k^4 .
\end{equation}
Both terms are non-negative, so for $\Delta^{}_{SC}\neq0$ the Bogoliubov gap closes only at $k=0$ and only for $k_\xi^4+\Delta^2_{SC}=\Delta_0^2$, i.e., at $\lambda^{}_{SC}=0$.

The topological transition is thus at $\lambda^{}_{SC}=0$ and not at the normal-state Lifshitz point $\lambda=0$. For weak pairing $\lambda^{}_{SC}\simeq\lambda+\Delta^2_{SC}/2|\Delta^{}_0|$: level repulsion between $|l\up\rangle$ and $|\bar u\dn\rangle$ pushes the transition into the ring phase, to $$\lambda^{}_c=\sqrt{\Delta_0^2-\Delta^2_{SC}}-|\Delta^{}_0|.$$ In the window $\lambda^{}_c<\lambda<0$ the normal state has a Fermi ring, but the system is in the singular-metric phase. Figure~\ref{fig:Phase} shows the lattice Chern number of the occupied BdG bands~\cite{Fukui2005}: $|{\cal C}|=2$ inside the half-disk $(\lambda+|\Delta^{}_0|)^2+\Delta^2_{SC}<\Delta^2_0$ and ${\cal C}=0$ outside, in agreement with Eq.~(\ref{eq:lamSC}). The Chern  phase contains the line $k^2_\xi=0$ and extends to $k^2_\xi<0$ without a gap closing, so the chiral superconductor on the ring side is adiabatically connected to the paired Chern insulator of the filled band. For $\Delta^{}_{SC}>|\Delta^{}_0|$ no Chern  phase exists.

\no
{\it Effective theory.}---Near $M$ we project Eq.~(\ref{eq:BdG}) onto the two levels $\pm\lambda^{}_{SC}$ by L\"owdin partitioning~\cite{Lowdin1951,Winkler2003}, to second order in $u=k^2$~\cite{PRB}. With ${\bf C}=k^2_\xi/\rho$ and ${\bf S}=\Delta^{}_{SC}/\rho$,
\begin{equation}
\label{eq:Heff}
H^{}_{\rm eff} = \epsilon^{}_{\rm eff}(u)\tau^{}_3 + \Delta^{}_{\rm eff}(u)\left[\cos(2\theta^{}_k)\tau^{}_1 - \sin(2\theta^{}_k)\tau^{}_2\right],
\end{equation}
where $\theta^{}_k=\arctan(k^{}_2/k^{}_1)$,
\begin{eqnarray}
\label{eq:epseff}
\epsilon^{}_{\rm eff} &=& \lambda^{}_{SC} + {\bf C} u + \left(\frac{{\bf S}^2}{2\rho}-\frac{{\bf C}^2}{2|\Delta^{}_0|}\right)u^2 , \\
\label{eq:Deltaeff}
\Delta^{}_{\rm eff} &=& {\bf S} u - \frac{{\bf SC}(|\Delta^{}_0|+\rho)}{2|\Delta^{}_0|\rho}u^2 .
\end{eqnarray}
Equation~\eqref{eq:Heff} is a chiral $d+id$ superconductor with winding number $|W|=2$ and mass $\lambda^{}_{SC}$; its mass inversion at $\lambda^{}_{SC}=0$ changes Chern number ${\cal C}$ by 2. Its eigenvalues are $\pm E^{}_{\rm eff}$, with $E^{}_{\rm eff}=(\epsilon^2_{\rm eff}+\Delta^2_{\rm eff})^{1/2}$. Since ${\bf C}^2+{\bf S}^2=1$, the quasiparticle gap is $E^{}_{\rm gap}=\lambda^{}_{SC}$ for $\lambda^{}_{SC}>0$, and
\begin{equation}
\label{eq:Egap}
E^{}_{\rm gap} \simeq |\lambda^{}_{SC}|\,\frac{\Delta^{}_{SC}}{\sqrt{k_\xi^4+\Delta^2_{SC}}}, \ \lambda^{}_{SC}<0, 
\end{equation}
at $u=|\lambda^{}_{SC}|{\bf C}$. For $\Delta^{}_{SC}=0.3|\Delta^{}_0|$ and $\lambda^{}_{SC}=-0.02$, Eq.~(\ref{eq:Egap}) gives $0.00612$, against $0.00607$ from the $4\times4$ spectrum.

\begin{figure*}[t]
\includegraphics[width=14cm]{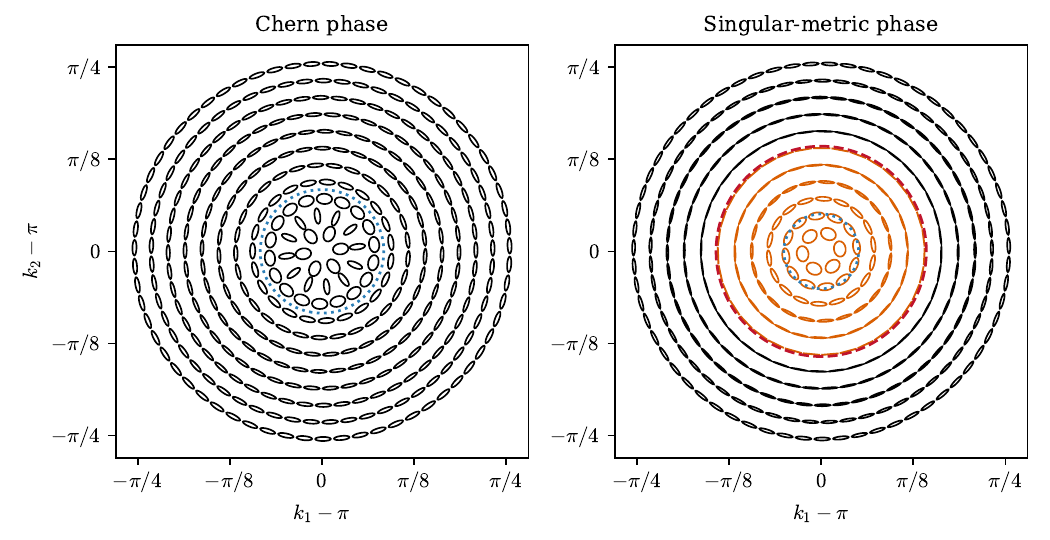}
\caption{
Metric bubbles, Eq.~(\ref{eq:BubbleEq}), of the Bogoliubov pair, from the asymptotic $4\times4$ model with $|\Delta^{}_0|=1$, $\Delta^{}_{SC}=0.3$, for $\lambda^{}_{SC}=-0.02$ (left, Chern phase) and $\lambda^{}_{SC}=+0.02$ (right, singular-metric phase); momenta are measured from $M$. Shapes and orientations are exact; sizes are normalized. Black (orange): $\Omega^{}_{12}>0$ ($<0$). Dashed red: contour $\det g=\Omega^{}_{12}=0$, Eq.~(\ref{eq:kc}). Dotted blue: normal-state Fermi ring, present in both panels. The full lattice model yields the same structure, with a contour radius smaller by 6\%~\cite{PRB}.
}
\label{fig:Visual}
\end{figure*}

\no
{\it Quantum geometry of the Bogoliubov pair.}---At each momentum, the two Bogoliubov bands closest to zero energy, $|\pm\rangle$ at $\pm E^{}_{dd}$, are particle-hole partners; we call them the {\em{Bogoliubov pair}}. Exciting the system from $|-\rangle$ to $|+\rangle$ breaks a Cooper pair at the lowest cost, $2E^{}_{dd}$, so the transitions within the Bogoliubov pair govern the low-frequency response. With the current operators $j^{}_\mu=\partial^{}_{k^{}_\mu}H^{}_{\rm BdG}$, the band-resolved quantum geometric tensor of the pair is
\begin{equation}
\label{eq:Q}
Q^{}_{\mu\nu} = \frac{\langle -|j^{}_\mu|+\rangle\langle +|j^{}_\nu|-\rangle}{4E^2_{dd}} = g^{}_{\mu\nu} - i\Omega^{}_{\mu\nu} ,
\end{equation}
which for a two-band Hamiltonian reduces to the familiar quantum metric and Berry curvature~\cite{Huhtinen2022}. Because $Q^{}_{\mu\nu}$ is an outer product of the vector $a^{}_\mu=\langle+|j^{}_\mu|-\rangle/2E^{}_{dd}$ with its conjugate, it has rank one, and
\begin{equation}
\label{eq:identity}
\det g = \Omega^2_{12}
\end{equation}
holds for any number of bands. The Berry curvature $\Omega^{}_{12}\propto|a^{}_+|^2-|a^{}_-|^2$, with $a^{}_\pm=(a^{}_1\mp ia^{}_2)/\sqrt2$, measures the handedness of the pair-breaking transition. Where it vanishes, the transition is linearly polarized and the metric becomes rank deficient.

For the effective theory~(\ref{eq:Heff}), $\Omega^{}_{12}=\partial^{}_u(\epsilon^{}_{\rm eff}/E^{}_{\rm eff})$, which vanishes where $\epsilon^{}_{\rm eff}/\Delta^{}_{\rm eff}$ is extremal; to leading order this gives $u^2_c\simeq2\rho\lambda^{}_{SC}$, present only for $\lambda^{}_{SC}>0$. For the $4\times4$ Hamiltonian~(\ref{eq:BdG}) with the asymptotic $H^{}_{\rm QCB}$ of Eq.~(\ref{eq:asym}), the geometry of the pair can be obtained exactly~\cite{PRB}. A rotation $e^{-i\theta^{}_k\sigma^{}_2}$ in sublattice space removes the angle $\theta^{}_k$; the tangential eigenvalue of $g$ remains finite, and
\begin{equation}
	\label{eq:Omexact}
	\Omega^{}_{12} = -\frac{\Delta^2_{SC}|\Delta^{}_0|^3\,k^2\,(\rho^2-R^2)}{E^3_{dd}\,\Gamma^2\,(\Gamma+w)} ,
\end{equation}
with $\Gamma=(\Delta_0^2\Delta^2_{SC}+\xi^2R^2)^{1/2}$ and $w=\Delta_0^2+k^2\xi$. The Berry curvature and the radial eigenvalue of $g$ therefore vanish exactly on the contour
\begin{equation}
	\label{eq:kc}
	\sqrt{k_c^4+\Delta_0^2}=\rho , \quad {\rm i.e.,}\quad k_c^4=\lambda^{}_{SC}(\lambda^{}_{SC}+2|\Delta^{}_0|) ,
\end{equation}
where the normal-state band splitting $2R(k)$ equals the splitting $2\rho$ of the interband-paired levels at $M$. Since $R\ge|\Delta^{}_0|$, the contour exists only in the singular-metric phase: it nucleates at $M$ exactly at the topological transition, grows as $k^2_c\propto\lambda_{SC}^{1/2}$, is independent of $\Delta^{}_{SC}$ at fixed $\lambda^{}_{SC}$, and $\Omega^{}_{12}\propto\rho^2-R^2$ changes sign across it.

Figure~\ref{fig:Visual} visualizes this through the metric bubbles,
\begin{equation}
\label{eq:BubbleEq}
(g^{-1})^{\mu\nu}\delta k^{}_\mu \delta k^{}_\nu = {\rm const} ,
\end{equation}
whose semi-axes scale as the square roots of the eigenvalues of $g$. In the Chern  phase $\Omega^{}_{12}$ has a single sign. In the singular-metric phase the bubbles inside the contour have opposite handedness. On approaching the contour the radial eigenvalue collapses, the bubble area $\pi\sqrt{\det g}=\pi|\Omega^{}_{12}|$ vanishes, and the bubbles degenerate into tangential line segments. The unsigned flux enclosed by the contour, ${\cal B}=\int_{|k|<k_c}d^2k\,|\Omega^{}_{12}|$, tends to $\pi(1-k^2_\xi/\rho)$, with $\rho=|\Delta^{}_0|$, as $\lambda^{}_{SC}\to0^+$. This equals $2\pi$ times the weight of the hole state $|\bar u\dn\rangle$ in the eigenvector of Eq.~\eqref{eq:Mblock} with eigenvalue $\lambda^{}_{SC}$, i.e., in the upper state of the Bogoliubov pair in the $M$ point, and is reached with a square-root cusp~\cite{PRB}.

\begin{figure*}[t]
\includegraphics[width=14cm]{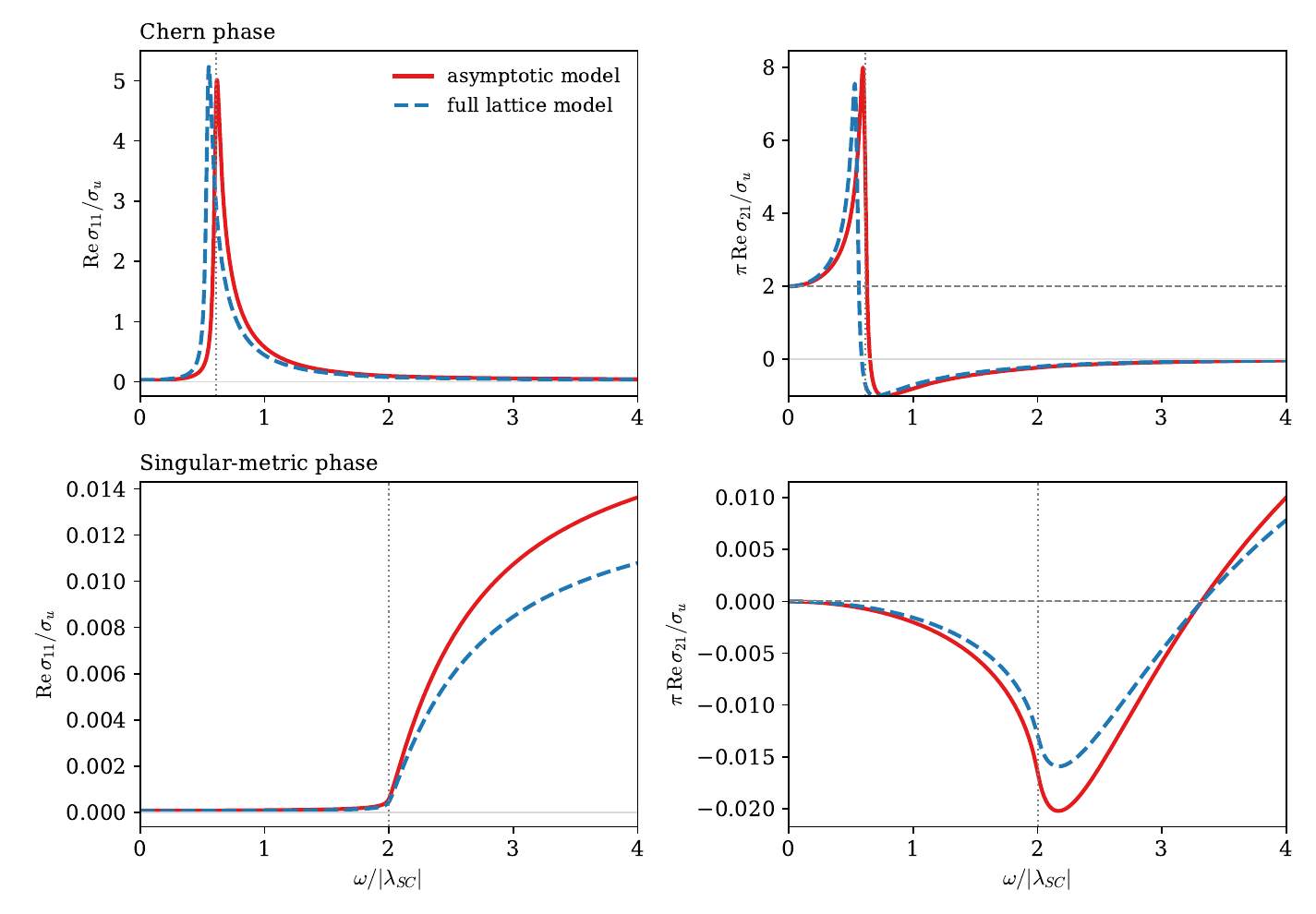}
\caption{
Spin conductivities of Eq.~(\ref{eq:BdG}) in units of $\sigma^{}_u=\hbar/8$ for $|\Delta^{}_0|=1$, $\Delta^{}_{SC}=0.3$, $\eta=0.02|\lambda^{}_{SC}|$. Top: $\lambda^{}_{SC}=-0.02$ ($\lambda=-0.067$, Chern phase); bottom: $\lambda^{}_{SC}=+0.02$ ($\lambda=-0.025$, singular-metric phase, with a normal-state Fermi ring). Solid red: asymptotic model; dashed blue: full lattice model. Gray dashed: quantized static value $-{\cal C}$; gray dotted: $2E^{}_{\rm gap}$ of Eq.~(\ref{eq:Egap}) (top) and $2\lambda^{}_{SC}$ (bottom).
}
\label{fig:Cond}
\end{figure*}

\no
{\it Spin conductivity.}---Since the Nambu spinor transforms with a uniform phase under spin rotations about $z$, the spin current is $j^{}_\mu=\partial^{}_{k^{}_\mu}H^{}_{\rm BdG}$~\cite{Senthil1999}. The interband Kubo formula~\cite{Kubo1957,Mahan2000} at $T=0$ reads
\begin{eqnarray}
\nn
\sigma^{}_{\mu\nu}(\omega) &=& \frac{i\hbar}{4}\int\frac{d^2k}{(2\pi)^2} \sum_{n\in{\rm occ}}\sum_{m\in{\rm emp}}\frac{1}{E^{}_{mn}} \\
\label{eq:Kubo}
&&\times\left[ \frac{M^{nm}_{\mu\nu}}{\omega-E^{}_{mn}+i\eta} + \frac{M^{nm}_{\nu\mu}}{\omega+E^{}_{mn}+i\eta} \right] ,
\end{eqnarray}
with $E^{}_{mn}=E^{}_m-E^{}_n$ and $M^{nm}_{\mu\nu}=\langle n|j^{}_\mu|m\rangle\langle m|j^{}_\nu|n\rangle$. Here $n$ runs over the two occupied (occ, negative-energy) and $m$ over the two empty (emp, positive-energy) Bogoliubov--de Gennes bands, and $\eta\to0^+$ is replaced by a small phenomenological broadening in the numerics. For a two-band Hamiltonian it reduces to the standard form, in which tensor $M^{nm}_{\mu\nu}$ is expressed through Eq.~(\ref{eq:Q}). The static Hall response is quantized~\cite{TKNN1982}: $\pi\,{\rm Re}\,\sigma^{}_{21}(0)/\sigma^{}_u=-\mathcal{C}$, which is $2$ in the Chern and $0$ in the singular-metric phase. 

In the Chern  phase the longitudinal conductivity has a pronounced resonance at $\omega^{}_{\rm res}=2E^{}_{\rm gap}\simeq0.61|\lambda^{}_{SC}|$, Eq.~(\ref{eq:Egap}), well below $2|\lambda^{}_{SC}|$. At the same frequency the Hall conductivity rises from its plateau, peaks, and changes sign. In the lattice model the resonance lies at $0.55|\lambda^{}_{SC}|$. The shift comes entirely from the momentum dependence $h^{}_2\simeq\Delta^{}_0(1-k^2/8)$ of the Haldane term: including it in the asymptotic model reproduces the lattice gap. In the singular-metric phase there is no resonance. ${\rm Re}\,\sigma^{}_{11}$ sets in at the threshold $2\lambda^{}_{SC}$, and $\sigma^{}_{21}$, which starts from zero, shows only a weak cusp there. This holds even though the normal state of this panel has a Fermi ring. The spin response thus tracks $\lambda^{}_{SC}$, not $\lambda$.

\no

\noindent{\it Outlook.}---It is interesting to consider realizing the system proposed in  this paper with ultracold atoms, that offer unprecedented possibilities of control and design (cf. \cite{LSA17}). The basic Hamiltonian  $H_{\rm QCB}$ is easily realized in a square lattice with two-component fermions, two-component bosons, or Bose-Fermi mixtures. Such systems naturally include on-site interaction (leading to $\Delta_{\rm SC}$ coupling). For the design of similar quantum simulators leading to exotic forms of superconductivity, see for instance \cite{DL10,MSL10,JGD13}. Even more interesting forms of control of both tunneling and interactions are offered by quantum simulators of non-standard Hubbard models (cf. \cite{DEH11,DGH15}); in all these cases the use of natural, or laser-induced dipole-dipole interactions may be essential (for a review see \cite{Bar08,LMS09}).
\no

\noindent{\it Conclusions.}---On-site singlet pairing in the Haldane-gapped checkerboard Chern band realizes a chiral $d+id$ superconductor with Chern number $|{\cal C}|=2$, but its topological transition is not the normal-state Lifshitz transition. Because the pairing is interband at the band edge, the transition is controlled by the superconducting Lifshitz mass $\lambda^{}_{SC}$ \eqref{eq:lamSC}. This opens a window in which the normal state has a Fermi ring but the system is in the singular-metric phase, and connects the chiral superconductor adiabatically to the paired Chern insulator. The rank-one identity $\det g=\Omega^2_{12}$ for the Bogoliubov pair holds for any number of bands. The singular contour of this quantum geometry nucleates at the $M$ point exactly at $\lambda^{}_{SC}=0$, which makes it a local, momentum-resolved fingerprint of the transition. Spectroscopically, the transition shows up as a jump between quantized spin Hall plateaus and the sub-gap resonance at $2E^{}_{\rm gap}$ of Eq.~(\ref{eq:Egap}). The transition thus represents a geometric critical phenomenon linking spectral reconstruction, Berry topology, quantum geometry, and dynamical response.\\

\begin{acknowledgments}
The Opole group acknowledges support from the Julian Schwinger Foundation for Physics Research under Grant No. JSF-22-10-0001A. 
M.L. acknowledges support from: MCIN/AEI (PGC2018-0910.13039/501100011033,  CEX2019-000910-S/10.13039/501100011033, Plan National STAMEENA PID2022-139099NB, I00, project funded by MCIN/AEI/10.13039/501100011033 and by the “European Union NextGenerationEU/PRTR" (PRTR-C17.I1), FPI); Fundació Cellex; Fundació Mir-Puig; 
Generalitat de Catalunya (European Social Fund FEDER and CERCA program;
Barcelona Supercomputing Center MareNostrum (FI-2023-3-0024); 
EU funding  (EU Horizon 2020 FET-OPEN QU-ATTO, 101168628, HORIZON-CL4-2022-QUANTUM-02-SGA  PASQuanS2.1. 

\end{acknowledgments}


%

\end{document}